\documentclass[aps,prl,reprint,twocolumn,superscriptaddress,floatfix,nopreprintnumbers]{revtex4-2}

\usepackage{amssymb}
\usepackage{amsmath}
\usepackage{booktabs}
\usepackage{graphicx}
\usepackage{dcolumn}
\usepackage{bm}
\usepackage[utf8]{inputenc}
\usepackage[T1]{fontenc}
\usepackage{microtype}

\begin{document}

\title{Two-commodity kinetic exchange: suppressed condensation, heavy tails}

\author{Pedro R. Del Santoro}
\email{pedrodelsantoro@gmail.com}
\affiliation{Instituto de Matem\'atica, Estat\'istica e F\'isica (IMEF), Universidade Federal do Rio Grande, Rio Grande, RS, Brazil}

\author{Alejandro M. F. Rivas}
\email{rivas@conicet.gov.ar}
\affiliation{
Departamento de Física Teórica (DFTIFSC), Comisi\'on Nacional de Energ\'ia At\'omica (CNEA) and CONICET, Buenos Aires, Argentina}

\date{\today}

\begin{abstract}

We introduce an autonomous two-commodity kinetic exchange model. A simple geometric condition couples two conserved inventories, suppressing the wealth condensation of one-dimensional models and yielding a bounded, non-ergodic stationary state. The same rule generates heavy-tailed fluctuations without external driving. The impact-volume relation has a robust effective exponent 
$\delta\simeq0.35$, systematically distinct from the empirical 
$\delta=1/2$. This shows that the square-root law is not universal: it requires microscopic ingredients beyond a minimal conservative exchange.
\end{abstract}

\maketitle

The possibility of describing asset price variations as random series was proposed by Bachelier \cite{bachelier1900theorie} at the beginning of the 20th century and later revived by Mandelbrot \cite{Mandelbrot1963}. Fama subsequently incorporated this view into the economic literature through the efficient-market framework \cite{Fama1965TheBO,Fama1995}. In the late 20th century, statistical-mechanics methods were introduced into the study of economic phenomena, particularly financial markets, giving rise to econophysics \cite{mantegna1999,stanley1999Econophysics}. Financial markets are complex systems in which interactions among many participants generate collective fluctuations. Microscopic models are useful not only because they can reproduce macroscopic statistical regularities, but because they make explicit the mechanisms by which individual interactions generate collective behavior. Such a mechanistic perspective helps distinguish structural effects from those arising from particular behavioral or phenomenological assumptions and may ultimately help inform interventions in complex social systems. Financial returns exhibit robust departures from Gaussian statistics, including heavy tails and excess kurtosis across markets and time scales \cite{Plerou1999scaling,Cont2001,Virasoro2011}. For a Gaussian distribution, the Pearson kurtosis is $\kappa=3$; hence $\kappa>3$ corresponds to positive excess kurtosis. The challenge is therefore not only to reproduce these statistical features, but to identify simple microscopic rules that generate them. 

Kinetic-exchange models provide a simple framework for this purpose. Agents exchange a conserved quantity through pairwise interactions, in analogy with molecular collisions in a gas \cite{Dragulescu2000-kd,Chakraborti2000-sl,Yakovenko2009}. Saving-propensity models generate broad stationary wealth distributions and Pareto-like tails \cite{Chatterjee2004Pareto,Patriarca2004,Bogho2019,Cui2022KineticMO}. A different class of exchange rules can instead produce condensation of the conserved quantity: in one-dimensional models with unbiased binary exchanges, the system approaches an absorbing state dominated by a single agent. This condensation has been established both numerically and analytically \cite{Rodr_guez_Achach_2006,IglesiasAlmeida2012,Cardoso2021}. This instability is generated by the exchange rule itself and shows that the dimensionality of the microscopic dynamics can determine the macroscopic state.

The distinction between the two classes of exchange rules is not only mathematical but economic. The one-dimensional Iglesias--Almeida rule \cite{IglesiasAlmeida2012,Cardoso2021}, which we adopt here as the reference for the condensation regime, describes transactions in which one agent transfers a non-storable good---labor, a consumption good, a service---and receives in return a conserved monetary quantity. The donor cannot recover the transferred good; only the money circulates, and its asymmetric accumulation drives the system toward a single-agent absorbing state. In a market for storable financial assets, by contrast, both sides of the transaction are conserved inventories: an agent can increase its holding of one commodity only by giving up part of the other. A minimal representation of this second class of exchanges therefore requires two separately conserved inventories.

We call the condition
\begin{equation}
\xi_a\xi_b<0
\label{eq:exchange_condition_intro}
\end{equation}
the \emph{commodity-exchange condition}. It requires the two commodity changes to have opposite signs, so an accepted event is a genuine exchange: one agent gives up one commodity and receives the other, while the collision partner undergoes the opposite transfer. In this sense the condition is not an additional assumption but the definition of an asset-for-asset exchange. We ask whether this minimal increase in exchange dimension can suppress the one-dimensional condensation instability without introducing an explicit redistributive bias, and what macroscopic properties it does or does not generate.

A second motivation is to delimit the scope of minimal microscopic mechanisms. Kinetic exchange models often reproduce one macroscopic regularity at a time, and it is rarely clear whether the same microscopic rule also generates other empirical properties that are not explicitly imposed. We therefore examine two questions with the same two-commodity dynamics. First, does the exchange condition suppress condensation without an explicit redistributive bias, and does the resulting stationary state depend on the initial condition? Second, does the same minimal rule generate a sublinear price-impact response $I(Q)\propto Q^\delta$, and if so, with which exponent?

The value of $\delta$ is itself debated. Some microscopic models attribute it to market-specific mechanisms such as order splitting, institutional trading, and long-memory order flow \cite{Gabaix2003institutional,Gabaix2006,FGLW2013,bouchaud2004fluctuations,farmer2005market}, while recent large-scale evidence from the Tokyo Stock Exchange supports a universal value $\delta=1/2$ across liquid stocks and individual traders \cite{SatoKanazawa2025}. A minimal model with no explicit microstructure provides a controlled test: if $\delta=1/2$ were a generic consequence of conservative exchange dynamics, the minimal rule should recover it; if instead it depends on specific mechanisms, the minimal rule should give a different value.

Consider an isolated ensemble of $N$ particles exchanging two distinct stockable commodities, $a$ and $b$, at discrete macroscopic intervals $n$. Within each interval, accepted microscopic transactions are labeled by $m=1,\ldots,N$. We use a double index: $\mathbf{x}_i^{(n,0)}=(x_{i,a}^{(n,0)},x_{i,b}^{(n,0)})$ denotes the state of agent $i$ at the beginning of interval $n$ (before any transaction), and $\mathbf{x}_i^{(n,m)}$ denotes the state after $m$ accepted transactions within that interval. Thus $\mathbf{x}_i^{(n+1,0)}\equiv\mathbf{x}_i^{(n,N)}$. Holdings are bounded,
\begin{equation}
\mathbf{x}_i^{(n,m)}=\left(x_{i,a}^{(n,m)},x_{i,b}^{(n,m)}\right),
\qquad 0\le x_{i,c}^{(n,m)}\le 1,
\end{equation}
with $c\in\{a,b\}$, and the dynamics preserve two independent global inventories,
\begin{equation}
\sum_{i=1}^{N}x^{(n,m)}_{i,a}=1,
\qquad
\sum_{i=1}^{N}x^{(n,m)}_{i,b}=1,
\label{eq:conservation}
\end{equation}
valid at every microscopic step $m$.

At microscopic step $m$ of interval $n$, a pair $(i,j)$ with $i\neq j$ is selected uniformly at random. Candidate changes for agent $i$ are obtained independently for the two commodities using a generalized loser rule,
\begin{equation}
\begin{aligned}
\xi_a^{(n,m)} &= \epsilon_a x^{(n,m-1)}_{j,a}-(1-\epsilon_a)x^{(n,m-1)}_{i,a},\\
\xi_b^{(n,m)} &= \epsilon_b x^{(n,m-1)}_{j,b}-(1-\epsilon_b)x^{(n,m-1)}_{i,b},
\end{aligned}
\label{eq:candidate_changes}
\end{equation}
where $\epsilon_a$ and $\epsilon_b$ are independent random variables sampled from a uniform distribution $U[\mu-\sigma,\mu+\sigma]$. We write $\boldsymbol{\xi}^{(n,m)}=(\xi_a^{(n,m)},\xi_b^{(n,m)})$ for the candidate change vector. Only candidates satisfying the commodity-exchange condition, Eq.~\eqref{eq:exchange_condition_intro}, are accepted:
\begin{equation}
\boldsymbol{\Delta}^{(n,m)}=
\begin{cases}
\boldsymbol{\xi}^{(n,m)}, & \xi_a\xi_b<0,\\
(0,0), & \text{otherwise}.
\end{cases}
\label{eq:exchange_rule}
\end{equation}
For an accepted event, agent $i$ receives $\boldsymbol{\Delta}^{(n,m)}$ and agent $j$ receives $-\boldsymbol{\Delta}^{(n,m)}$:
\begin{equation}
\begin{split}
\mathbf{x}_i^{(n,m)} &= \mathbf{x}_i^{(n,m-1)} + \boldsymbol{\Delta}^{(n,m)},\\
\mathbf{x}_j^{(n,m)} &= \mathbf{x}_j^{(n,m-1)} - \boldsymbol{\Delta}^{(n,m)}.
\end{split}
\end{equation}
Thus, each accepted transaction conserves both global inventories while exchanging the two commodities in opposite directions. Since the pair $(i,j)$ is drawn uniformly at random at each step, some agents may participate in multiple transactions within a given interval while others do not participate at all.

The two-dimensional nature of the model naturally introduces the concept of a relative exchange rate, or price, between commodities. For an accepted trade at step $m$ of interval $n$, we define the local price of commodity $b$ in terms of commodity $a$ as
\begin{equation}
p_{n,m} \equiv \left|\frac{\xi_b^{(n,m)}}{\xi_a^{(n,m)}}\right|.
\label{eq:price}
\end{equation}
This price is not imposed externally but emerges endogenously from the agents' states and the stochastic realization of $\epsilon_a,\epsilon_b$. The daily closing price is the arithmetic mean over the $N$ accepted transactions of that interval,
\begin{equation}
P_n=\frac{1}{N}\sum_{m=1}^{N}p_{n,m},
\end{equation}
and the daily logarithmic return is
\begin{equation}
r_n=\ln(P_n/P_{n-1}).
\label{eq:return}
\end{equation}

We simulate $N=1000$ particles for $n=4000$ macroscopic steps. At each step the microscopic collision loop continues until $N$ effective transactions have been accepted. The initial state is homogeneous, $x^{(0,0)}_{i,a}=x^{(0,0)}_{i,b}=1/N$, with $P_0=1$. 
Throughout the paper we use $(\mu,\sigma)=(0.55,0.09)$ as a reference point,
deep inside the region where the model has non-trivial dynamics. In economic
terms, this corresponds to a weakly biased exchange with moderate heterogeneity
among agents. The specific
value is not essential: the parameter scan reported in the Supplemental
Material \cite{SM}, covering $\mu\in[0.50,0.62]$ and $\sigma\in[0.05,0.20]$,
shows that the qualitative results---suppression of condensation, heavy-tailed
returns, and an effective exponent $\delta\simeq0.35$---are stable across the
entire accessible region.

\begin{figure}[t]
\centering
\includegraphics[width=\linewidth]{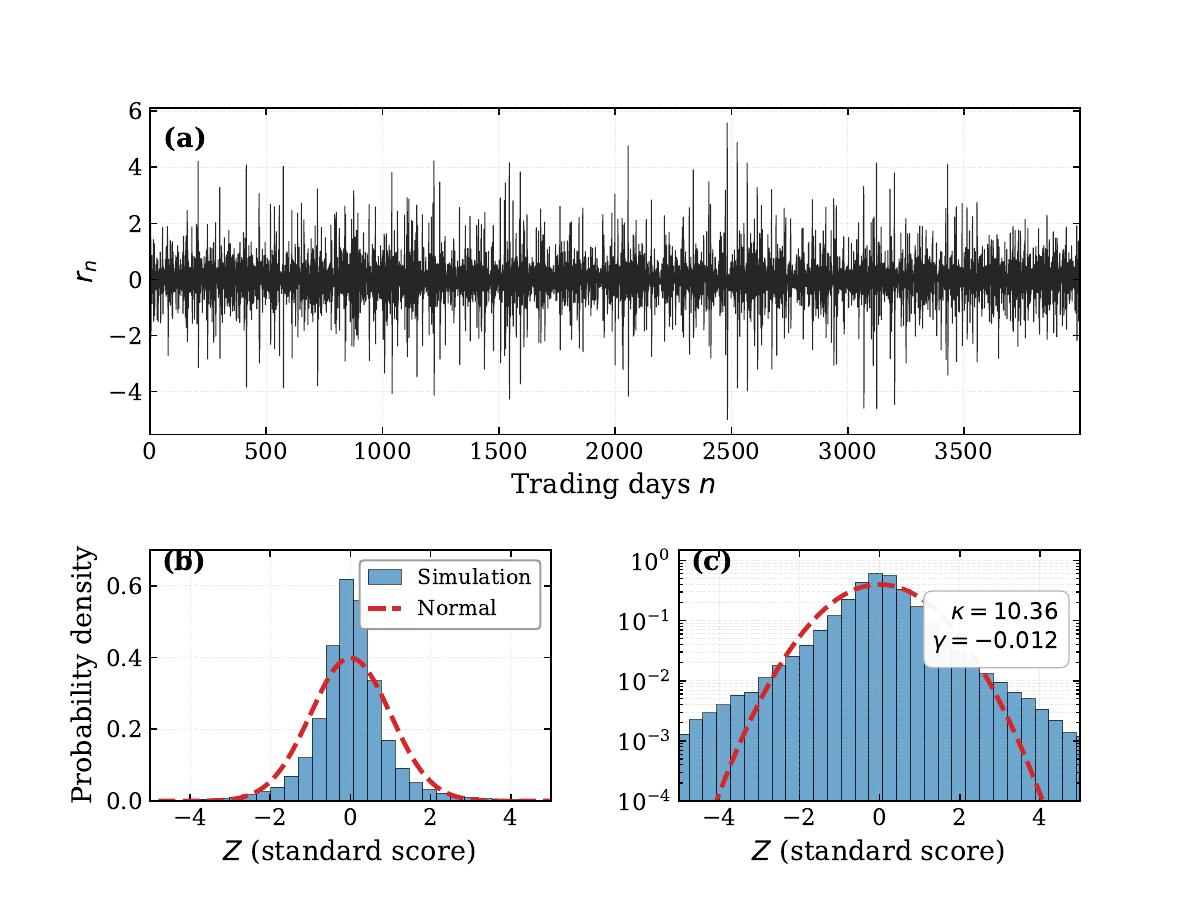}
\caption{Intermittent and non-Gaussian returns for $N=1000$, $\mu=0.55$, and $\sigma=0.09$.
(a) Standardized log-return trajectory $r_n$ over 4000 steps. (b) Probability density of standardized returns on a linear scale, together with a Gaussian reference. (c) The same distribution on a semilogarithmic scale. Across $M=20$ independent realizations pooled ($8\times10^4$ returns), the Pearson kurtosis is $\kappa=10.36$ and the skewness is $\gamma=-0.012$.}
\label{fig:returns_distributions_grid}
\end{figure}

Figure~\ref{fig:returns_distributions_grid} shows the resulting return trajectory and the distribution of standardized returns for the representative parameters $\mu=0.55$ and $\sigma=0.09$.

The return distribution is distinctly non-Gaussian. Across $M=20$ independent realizations pooled, the Pearson kurtosis is
\begin{equation}
\kappa=\frac{\mu_4}{\sigma_r^4}=10.36,
\end{equation}
while the skewness $\gamma=\mu_3/\sigma_r^3$ is $-0.012$. For a Gaussian distribution, $\kappa=3$, so the model has excess kurtosis $7.36$. Table~\ref{tab:table1} compares these statistics with daily data for the S\&P 500, Brent crude oil, Sugar No.~11, and Copper High Grade \cite{YahooFinanceSP500,YahooFinance_Brent_NYMEX,YahooFinanceSugar2024,YahooFinanceCopper}. The model therefore produces a heavy-tailed return distribution with a kurtosis comparable in scale to the market series in Table~\ref{tab:table1}, although their negative skewness is not reproduced.

\begin{table}[b]
\centering
\small
\caption{Daily return statistics for the market series over a 4000-day window matching the simulation, and for the kinetic model. The market data are daily records of the S\&P 500, Brent crude oil, Sugar No.~11, and Copper High Grade. The reported kurtosis is the Pearson kurtosis, $\kappa=\mu_4/\sigma_r^4$, and the skewness is $\gamma=\mu_3/\sigma_r^3$. Both quantities are dimensionless and therefore directly comparable between the model and the market series.}
\label{tab:table1}
\begin{tabular}{lcc}
\hline
\textbf{System / Asset} & Kurtosis ($\kappa$) & Skewness ($\gamma$) \\
\hline
S\&P 500 Index &  16.27 & -0.66 \\
Brent Crude Oil &  15.92 & -0.95 \\
Sugar \#11 &  7.01 & -0.83 \\
Copper High Grade &  30.05 & -1.54 \\
\midrule
\textbf{Kinetic Model} &  \textbf{10.36} & \textbf{-0.012} \\
\hline
\end{tabular}
\end{table}

The same dynamics lead to a non-condensed stationary distribution of particle values. To compare particles carrying different amounts of the two commodities, we assign the instantaneous wealth value
\begin{equation}
w_i(n)=x_{i,a}^{(n,N)}+P_n x_{i,b}^{(n,N)},
\label{eq:wealth}
\end{equation}
which is a price-dependent valuation rather than a separately conserved quantity. The ordered values define the standard Gini index
\begin{equation}
G=\frac{2\sum_{i=1}^{N} i w_i}{N\sum_{i=1}^{N}w_i}-\frac{N+1}{N}.
\label{eq:gini}
\end{equation}

\begin{figure}[t]
\centering
\includegraphics[width=\linewidth]{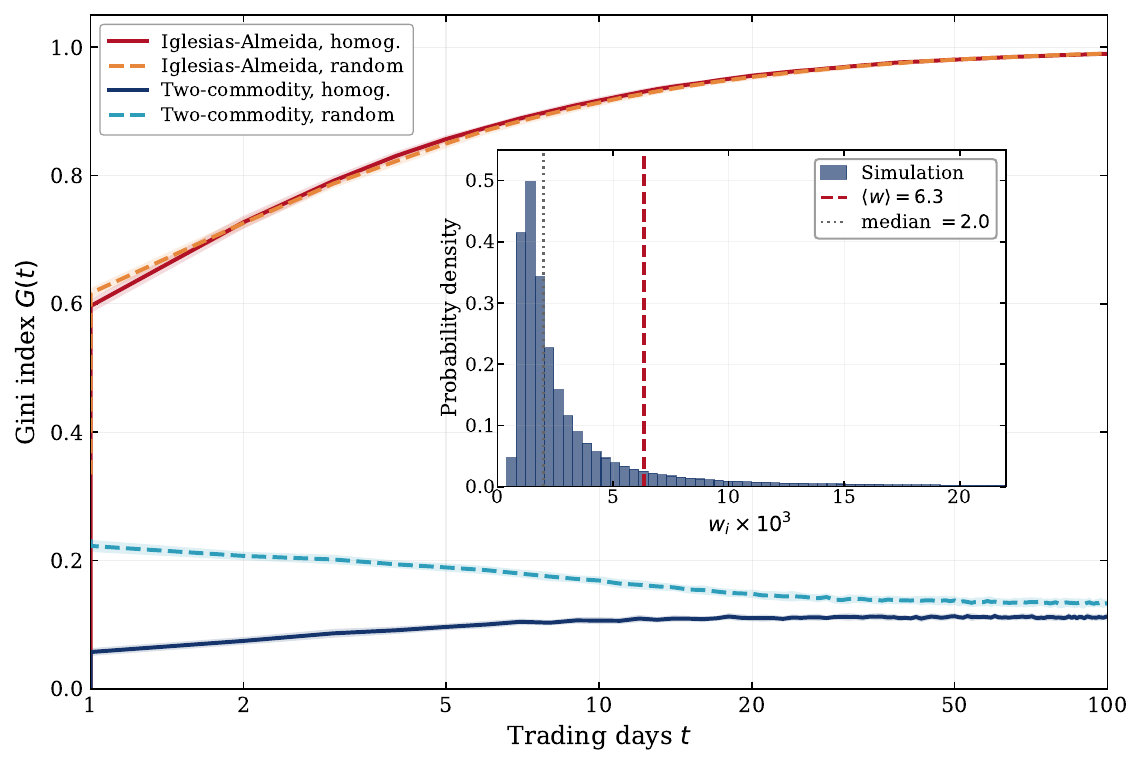}
\caption{Wealth condensation in the one-dimensional Iglesias--Almeida rule and in the two-commodity model. The Gini index $G(t)$ is shown for four scenarios, averaged over $M=30$ independent realizations with $\pm1\sigma$ bands. The one-dimensional rule (red, orange) condenses toward $G\to1$ regardless of the initial condition. The two-commodity model (blue, cyan) reaches a bounded stationary state whose value depends on the initial condition, revealing non-ergodicity. Inset: stationary probability density of the individual value $w_i$ for the two-commodity model with homogeneous initial condition, accumulated over the last 150 days of 30 realizations. The distribution is unimodal and bounded, in sharp contrast to the delta-like concentration produced by the one-dimensional rule. Parameters: $N=1000$, $\mu=0.55$, $\sigma=0.09$.}
\label{fig:prevention_condensation}
\end{figure}

Figure~\ref{fig:prevention_condensation} shows the temporal evolution of $G(t)$ and the stationary distribution of $w_i$. Starting from $G(0)=0$, the one-dimensional Iglesias--Almeida rule approaches $G=1$, whereas the two-commodity dynamics relax to a bounded stationary state. The commodity-exchange condition removes candidate updates that would increase both commodities for the same member of a pair, thereby eliminating a class of directions that would otherwise permit simultaneous accumulation. The stationary value of the Gini index depends on the initial condition: for a homogeneous initial state we find $\bar G=0.11\pm0.01$, while for a random initial state (independent uniform distributions for $x_{i,a}$ and $x_{i,b}$, normalized to unit total) we find $\bar G=0.14\pm0.01$. This difference, well above the statistical uncertainty from $M=30$ independent realizations per scenario, shows that the two-commodity exchange rule does not fully mix the state space and that the initial heterogeneity leaves a persistent fingerprint on the stationary wealth distribution. The value distribution remains bounded in both cases.

The non-Gaussian state persists when the system size is increased. Supplemental simulations at $N=500$, $1000$, and $2000$ retain the qualitative intermittent structure; at $N=2000$ the Pearson kurtosis is $\kappa=12.53$ with skewness $\gamma=0.082$. These tests support finite-size robustness beyond the $N=1000$ case.

\begin{figure}[t]
\centering
\includegraphics[width=\linewidth]{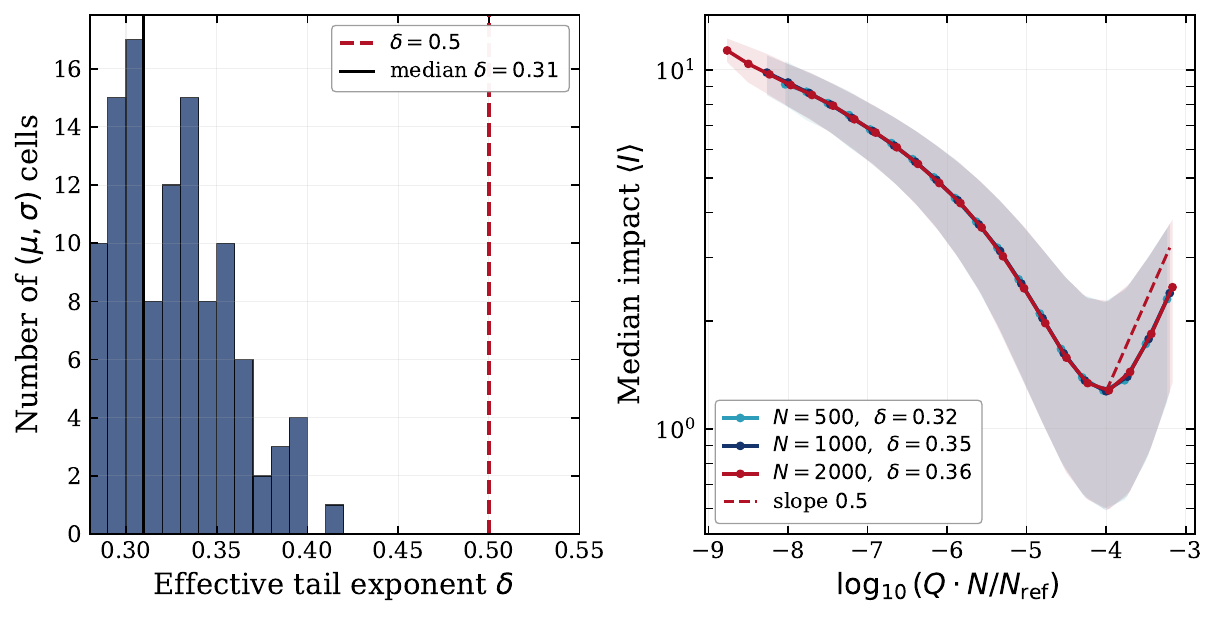}
\caption{Impact--volume relation in the two-commodity model.
(a) Distribution of the effective tail exponent $\delta$ obtained by fitting
the large-volume branch of the impact--volume relation over $130$ points in the
$(\mu,\sigma)$ plane. The dashed red line marks $\delta=0.5$. No parameter
combination reaches it; the median is $\delta\simeq0.31$.
(b) Median impact $\langle I\rangle$ as a function of the (binned) traded volume
$Q$ at the reference parameters $(\mu,\sigma)=(0.55,0.09)$, for system sizes
$N=500,1000,2000$. Shaded bands are the interquartile range of $I$ within each
bin of $Q$. The horizontal axis is rescaled by $N/N_{\rm ref}$ with
$N_{\rm ref}=1000$, so that the three curves overlap if the exponent is
$N$-independent; the overlap confirms that it is. The dashed line is a reference
of slope $0.5$. In the large-volume tail the fitted exponents are
$\delta\simeq0.35$ over a window of about $0.8$ decades. Parameters: $M=20$
realizations for (a), $M=30$ for (b); warmup 100 days.}
\label{fig:impact_exponent}
\end{figure}

We next examine whether the same minimal rule generates a sublinear
price-impact response. At the daily level, the impact is
$I_n\equiv|r_n|=|\ln(P_n/P_{n-1})|$, so that price impact and return contain
the same information up to the sign. This daily observable, however, cannot
support a power-law fit: the daily volume $Q_n=\sum_m|\xi_a^{(n,m)}|$ is a sum
of $N=1000$ approximately independent contributions and therefore has a range
of only about $0.05$ decades. We therefore turn to the natural microscopic
observable, the per-transaction pair $(Q^{(n,m)},I^{(n,m)})$, where
$Q^{(n,m)}=|\xi_a^{(n,m)}|$ is the amount of commodity $a$ (the numeraire)  transferred in a
single accepted transaction and $I^{(n,m)}=|\ln(p_{n,m}/p_{n,m-1})|$ is the
logarithmic change of the local exchange price between consecutive accepted
transactions within the same day. The first transaction of each day is excluded
from this definition, since it has no predecessor within the day. 
We collect these pairs over $M=30$ independent realizations, discard the first 100 days of each run, and bin the data logarithmically.
Figure~\ref{fig:impact_exponent}(a) shows the distribution of the effective exponent $\delta$ obtained by fitting the large-volume branch of the median impact--volume relation over a grid of $130$ points in the $(\mu,\sigma)$ plane, and Fig.~\ref{fig:impact_exponent}(b) shows the relation itself at the reference parameters for three system sizes $N=500,1000,2000$. Two features are evident. First, the impact--volume relation is non-monotonic: it decreases for small traded volumes and increases for large ones, with a minimum at an intermediate scale. Second, in the large-volume tail the impact grows sublinearly with an effective exponent $\delta=0.35\pm0.02$, stable across system sizes and across the parameter plane, but systematically below the value $\delta=1/2$. No parameter combination in the accessible region reaches $\delta=0.5$. The fitting window is limited to about $0.8$ decades by the intrinsic width of the stationary distribution of holdings, which cannot be extended without modifying the exchange rule itself.

The effective exponent $\delta\simeq0.35$ arises because the traded volume
$Q^{(n,m)}$ and the local price $p_{n,m}$ are only weakly correlated in the
stationary state: $p_{n,m}$ depends primarily on the instantaneous holdings and
on the current draws of $\epsilon_a,\epsilon_b$, and only through the trivial
denominator $\xi_a$ on the size of the transaction. This value is stable across
system sizes and across the parameter plane, and it favors the interpretation
that $\delta$ is not a universal constant but depends on the microscopic
mechanisms at play \cite{Gabaix2003institutional,Gabaix2006,FGLW2013}: the value
$\delta=1/2$ reported for the Tokyo Stock Exchange \cite{SatoKanazawa2025}
presumably requires a genuine coupling between order size and price, absent from
the minimal rule.

In summary, the two-commodity extension changes the collective behavior of the
one-dimensional Iglesias--Almeida rule through the commodity-exchange condition
$\xi_a\xi_b<0$. Three positive results emerge from the same autonomous dynamics.
First, the condition suppresses wealth condensation: while the one-dimensional
rule approaches $G=1$, the two-commodity model reaches a bounded stationary
state with $\bar G\in[0.11,0.14]$. Second, the same microscopic rule generates
intermittent, strongly non-Gaussian price fluctuations, with $\kappa=10.36$ well
above the Gaussian value and comparable in scale to the market series in
Table~\ref{tab:table1}; these heavy tails emerge without external shocks,
time-dependent parameters, or behavioral rules. Third, the stationary state is
not ergodic in the wealth distribution, as the initial condition leaves a
persistent fingerprint on $\bar G$. A fourth result delimits the universality
of the square-root law: the model produces only a weak, mechanical coupling
between traded volume and price, with an effective exponent $\delta\simeq0.35$.

The main contribution is not a fitted distribution or a particular empirical
number, but the identification of what a minimal geometric exchange condition
can and cannot generate. Two conserved commodities and one simple exchange rule
are sufficient to move the system from condensation to a bounded non-ergodic
stationary state and to produce heavy-tailed returns, without external driving.
The same rule is \emph{not} sufficient to generate a sublinear price-impact
response of the empirical kind: a genuine coupling between order size and price
appears to be a necessary ingredient. This separation between what follows from
the exchange structure alone and what requires additional microscopic physics
is itself the mechanistic content of the model.

\section*{Author Contributions}

The core theoretical model, mathematical algorithms, and parallel simulation architectures were codeveloped and executed through a shared effort by both authors. P.R.D.S. and A.M.F.R. jointly drafted, reviewed, and approved the final submission version of the manuscript.

\section*{Acknowledgements}
The authors sincerely thank Celia Anteneodo and Sebastian Gonçalves for stimulating discussions and for kindly reviewing the manuscript. Gratitude is expressed to the Departamento de Física (GIyA, CNEA) and the Instituto de Matemática, Estatística e Física (IMEF, FURG) for providing the computational infrastructure. Specifically, the authors acknowledge financial support from CONICET under Grant No. PIP 2022-2024 GI - 11220210100208CO.

\section*{Data and Code Availability}
The source code of the simulation engines and the datasets generated during the current study will be made available in an open repository under the MIT license. The market data used in Table~\ref{tab:table1} were obtained from Yahoo Finance, including the S\&P 500 (\textasciicircum GSPC), Brent Crude Oil (BZ=F), Sugar \#11 (SB=F), and Copper High Grade (HG=F), all available at \url{https://yahoo.com}.

\section*{Declaration of Generative AI in the Manuscript Preparation}
During the preparation of this work, DeepSeek assisted with the development of the numerical code, figures, and text, while Gemini (Google) was utilized for critical reading. The authors directed the work, verified all final results, and remain solely responsible for the content and integrity of the manuscript.

\section*{Conflict of Interest}
The authors declare that they have no known competing financial interests or personal relationships that could have appeared to influence the work reported in this Letter.

\clearpage
\onecolumngrid
\setcounter{figure}{0}
\setcounter{table}{0}
\setcounter{equation}{0}
\renewcommand{\thefigure}{S\arabic{figure}}
\renewcommand{\thetable}{S\arabic{table}}
\renewcommand{\theequation}{S\arabic{equation}}

\begin{center}
{\large\bfseries Supplemental Material for\\[2pt]
``Two-commodity kinetic exchange: suppressed condensation, heavy tails''}\\[6pt]
Pedro R. Del Santoro and Alejandro M. F. Rivas
\end{center}
\vspace{1em}

\section{Algorithmic Implementation of the Coupled Clearing Constraints}
The microscopic dynamics are simulated with a Monte Carlo engine. Each macroscopic interval (day) contains $N$ accepted transactions. The accepted events are labeled by $m=1,\ldots,N$. A warm-up window of $100$ days is discarded from all analyses reported below, and each day is subject to a hard cap of $50N$ microscopic attempts; parameter combinations in which the cap is reached on more than $50\%$ of the days are flagged as dynamically frozen and excluded from the scan.

\noindent\makebox[\linewidth]{\rule{\textwidth}{0.6pt}}
\noindent\textbf{Algorithm S1: Multi-Commodity Geometric Kinetic Exchange Engine}\par
\noindent\makebox[\linewidth]{\rule{\textwidth}{0.4pt}}
\begin{small}
\begin{enumerate}
    \item \textbf{Initialization ($n=0$):}
    \begin{itemize}
        \item Set $N=1000$ particles and $N_{days}=4000$.
        \item Either a homogeneous initial condition $x^0_{i,a}=x^0_{i,b}=1/N$ or a random initial condition $x^0_{i,a}=u_i/\sum_j u_j$, $x^0_{i,b}=v_i/\sum_j v_j$ with $u_i,v_i\sim U[0,1]$ independently (see the section on ergodicity below).
        \item Set the initial clearing price $P_0=1$.
    \end{itemize}
    \item \textbf{Macroscopic time loop ($n=1,\ldots,N_{days}$):}
    \begin{itemize}
        \item Set $N_{eff}=0$ and $Q_n=0$.
        \item Set the microscopic transaction index to $m=0$.
        \item \textbf{Microscopic collision loop: while $N_{eff}<N$ and attempts $<50N$}
        \begin{enumerate}
            \item Select a random pair $(i,j)$ with $i\neq j$.
            \item Draw independent $\epsilon_a,\epsilon_b\sim U[\mu-\sigma,\mu+\sigma]$, with $\mu=0.55$ and $\sigma=0.09$ unless otherwise stated.
            \item Compute candidate changes from the current microscopic state,
            \begin{align*}
            \xi_a &= \epsilon_a x^{(n,m)}_{j,a}-(1-\epsilon_a)x^{(n,m)}_{i,a},\\
            \xi_b &= \epsilon_b x^{(n,m)}_{j,b}-(1-\epsilon_b)x^{(n,m)}_{i,b}.
            \end{align*}
            \item \textbf{Commodity-exchange condition:} accept the candidate only if $\xi_a\xi_b<0$. For an accepted event, update
            \begin{align*}
            x^{(n,m+1)}_{i,c}&=x^{(n,m)}_{i,c}+\xi_c,\\
            x^{(n,m+1)}_{j,c}&=x^{(n,m)}_{j,c}-\xi_c,
            \end{align*}
            with $\xi_c$ for $c\in\{a,b\}$. Accumulate the daily traded volume,
            \begin{equation*}
            Q_n\leftarrow Q_n+|\xi_a|,
            \end{equation*}
            and compute the local exchange price $p_{n,m+1}=|\xi_b/\xi_a|$.
            \item \textbf{Reject otherwise:} leave the microscopic state unchanged and do not increment $N_{eff}$.
            \item For an accepted event, increment $N_{eff}$ and $m$ by one.
        \end{enumerate}
        \item After $N$ accepted events, compute the daily clearing price
        \begin{equation*}
        P_n=\frac{1}{N}\sum_{m=1}^{N}p_{n,m},
        \end{equation*}
        and the daily return,
        \begin{equation*}
        r_n=\ln(P_n/P_{n-1}).
        \end{equation*}
    \end{itemize}
\end{enumerate}
\end{small}
\noindent\makebox[\linewidth]{\rule{\textwidth}{0.6pt}}

Two different observables are used in the main text and in this Supplemental Material. The daily series $P_n$, $r_n$, and $Q_n$ defined above are used for the return statistics (Fig.~1 and Table~I of the Letter) and for the wealth distributions (Fig.~2 of the Letter). For the impact--volume analysis, however, the natural microscopic observable is the pair $(Q_m,I_m)$ formed at the level of individual accepted transactions:
\begin{equation}
Q_m=|\xi_a^{(m)}|,\qquad I_m=|\ln(p_m/p_{m-1})|,
\end{equation}
where $p_m$ is the local exchange price of the $m$-th accepted transaction, and the index $m$ runs over all accepted events across all days. The daily average $Q_n=\sum_m|\xi_a^{(n,m)}|$ has a range of only about $0.05$ decades because it sums $N=1000$ approximately independent contributions, so it cannot support a reliable power-law fit. The per-transaction pair $(Q_m,I_m)$ spans about $2.7$ decades, which is the range over which we test the square-root law.

\section{Fit Methodology for the Tail Exponent}
\label{sec:fit_method}
For each parameter combination $(\mu,\sigma)$ and each system size $N$, the per-transaction pairs $(Q_m,I_m)$ are accumulated over $M$ independent realizations. The data are binned logarithmically in $Q$ using $30$ bins spanning $[\log_{10}Q_{\min},\log_{10}Q_{\max}]=[-10,-2]$, and the median of $I$ is computed in each bin, discarding bins with fewer than $50$ samples. The median is preferred over the mean because the distribution of $I$ at fixed $Q$ is heavy-tailed.

The resulting median curve is non-monotonic: it decreases for small $Q$ and increases for large $Q$, with a minimum at an intermediate scale. To fit only the large-$Q$ branch, we apply a five-point running median to smooth the curve, locate the position of the global minimum of the smoothed curve, and fit $\log_{10}\langle I\rangle$ against $\log_{10}Q$ over all bins to the right of that minimum. If fewer than four bins satisfy the count threshold, the fit falls back to the last five valid bins. The fitted slope is the effective exponent $\delta$. The span of the fit window is defined as the difference between the maximum and minimum $\log_{10}Q$ over the fitted bins.

The same pipeline is used in the parameter scan reported below and in the main-text Fig.~3, so that the distribution of $\delta$ over the parameter plane and the individual curves are directly comparable.

\section{Parameter-Space Mapping of the Tail Exponent}
\label{sec:scan}
The $(\mu,\sigma)$ plane is scanned on a two-dimensional grid using the per-transaction observables defined in the preceding section. We use $N=1000$ particles, $M=20$ independent realizations per grid point, a warm-up of $100$ days, and $2000$ days of accumulated statistics per realization. The scan covers $\mu\in[0.50,0.62]$ and $\sigma\in[0.05,0.20]$, excluding the corner regions $\mu+\sigma\ge0.98$ and $\mu-\sigma\le0.02$ where the uniform distribution $U[\mu-\sigma,\mu+\sigma]$ would touch the boundaries $0$ or $1$.

\begin{figure}[htbp]
\centering
\includegraphics[width=0.72\textwidth]{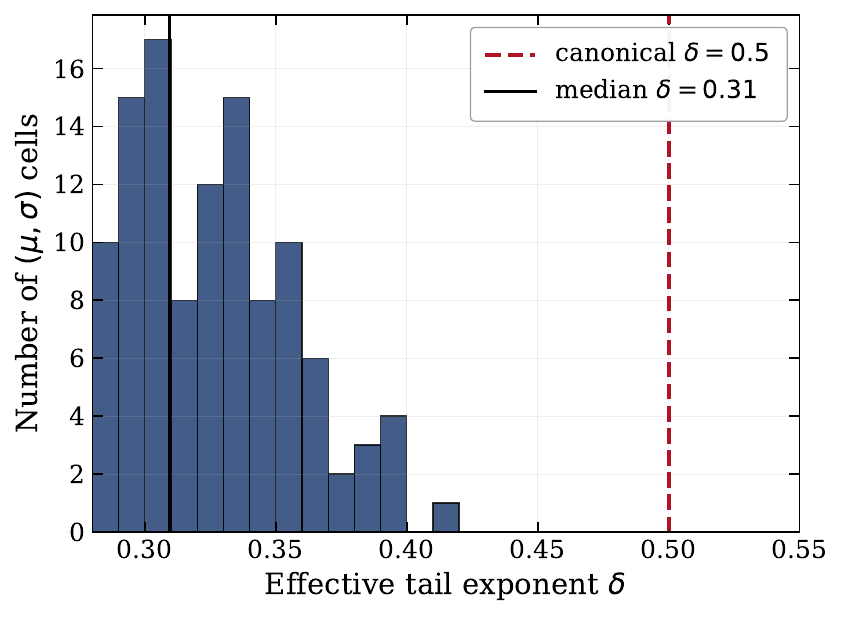}
\caption{Distribution of the effective tail exponent $\delta$ obtained by fitting the large-volume branch of the impact--volume relation over the $(\mu,\sigma)$ parameter plane, using the per-transaction observables defined in the section on fit methodology. The dashed red line marks $\delta=0.5$. The solid black line marks the median $\delta=0.31$. Parameters: $N=1000$, $M=20$, $2000$ days per realization, warm-up $100$ days.}
\label{fig:sm_hist_delta}
\end{figure}

For each grid point, the effective tail exponent $\delta$ is obtained from the large-$Q$ branch of the median curve as described above. Figure~\ref{fig:sm_hist_delta} shows the resulting distribution of $\delta$. Across the $130$ grid points with reliable fits, the exponent lies in the range $\delta\in[0.28,0.42]$, with a median of $0.31$. No parameter combination reaches the value $\delta=1/2$. The distribution is unimodal and its right tail falls off before $0.5$.

A subset of grid points, all located at small $\sigma$ and $\mu$ sufficiently far from $0.5$, exhibits a dynamically frozen regime: the acceptance rate of the commodity-exchange condition falls so low that fewer than $N$ transactions can be accepted per day even with the attempt cap of $50N$. These points are excluded from the histogram. This frozen region is a property of the geometric exchange condition itself: when $\epsilon_a$ and $\epsilon_b$ are drawn from a narrow interval not straddling the threshold $x_{i,c}/(x_{i,c}+x_{j,c})$, the sign condition $\xi_a\xi_b<0$ is almost never satisfied.

The corresponding parameters and fitted exponents for all grid points are listed in Table~\ref{tab:scan}. For reference, a Gaussian distribution has Pearson kurtosis $\kappa=3$; the values reported in the main text therefore correspond to positive excess kurtosis.

\begin{table}[htbp]
\centering
\small
\caption{Representative sample of the parameter scan. The full table ($130$ rows) is provided in the source repository. Columns: distribution mean $\mu$, distribution spread $\sigma$, effective tail exponent $\delta$, fit-window span in decades, coefficient of determination $R^2$ of the log-log fit, and stationary Gini index $\bar G$.}
\label{tab:scan}
\begin{tabular}{cccccc}
\hline
$\mu$ & $\sigma$ & $\delta$ & span (dec) & $R^2$ & $\bar G$ \\
\hline
0.550 & 0.090 & 0.35 & 0.8 & 0.996 & 0.11 \\
0.550 & 0.150 & 0.38 & 0.8 & 0.992 & 0.13 \\
0.569 & 0.093 & 0.41 & 0.8 & 0.996 & 0.15 \\
0.586 & 0.157 & 0.38 & 0.8 & 0.993 & 0.19 \\
0.603 & 0.200 & 0.35 & 0.8 & 0.991 & 0.25 \\
0.620 & 0.136 & 0.33 & 1.1 & 0.983 & 0.26 \\
\hline
\end{tabular}
\end{table}

\section{Ergodicity and Initial-Condition Dependence}
\label{sec:ergodicity}
The stationary state of the two-commodity model depends on the initial condition, as shown by the comparison of two protocols: a homogeneous initial state $x^0_{i,a}=x^0_{i,b}=1/N$ and a random initial state obtained by drawing $x^0_{i,a}=u_i/\sum_j u_j$ and $x^0_{i,b}=v_i/\sum_j v_j$ with $u_i,v_i\sim U[0,1]$. Figure~2 of the Letter shows the Gini index $G(t)$ for both cases, averaged over $M=30$ independent realizations with $\pm1\sigma$ bands, and contrasted with the one-dimensional Iglesias--Almeida rule~\cite{IglesiasAlmeida2012} which condenses toward $G\to1$ regardless of the initial condition.

For the two-commodity model we find $\bar G=0.11\pm0.01$ for the homogeneous initial condition and $\bar G=0.14\pm0.01$ for the random initial condition. The difference is well above the statistical uncertainty of the ensemble average, and persists over the entire simulated window (up to $500$ days). This indicates that the two-commodity exchange rule does not fully mix the state space: the dual conservation law slows the relaxation of the initial heterogeneity. The same non-ergodicity has no visible effect on the return statistics or on the shape of the tail exponent $\delta$, which we verified is within statistical error for both initial conditions.

In the one-dimensional reference case, by contrast, the rule $\Delta w=\min(w_i,w_j)$ with random direction (the Iglesias--Almeida rule) drives the system toward a single-agent absorbing state for both initial conditions, with $G\to1$ within a few hundred days. This contrast is the physical content of the main-text Fig.~2.

\section{Finite-Size Scaling and Robustness}
To test finite-size robustness, simulations are repeated for $N=500$, $N=1000$, and $N=2000$.

The finite-size tests in Fig.~\ref{fig:sm_finite_scaling} show persistence of the non-Gaussian fluctuations as $N$ increases. At $N=2000$, the Pearson kurtosis is $\kappa=12.53$ and the skewness is $\gamma=0.082$. These results support persistence beyond the smallest systems studied, but do not by themselves establish a thermodynamic limit.

\begin{figure}[htbp]
\centering
\includegraphics[width=0.72\textwidth]{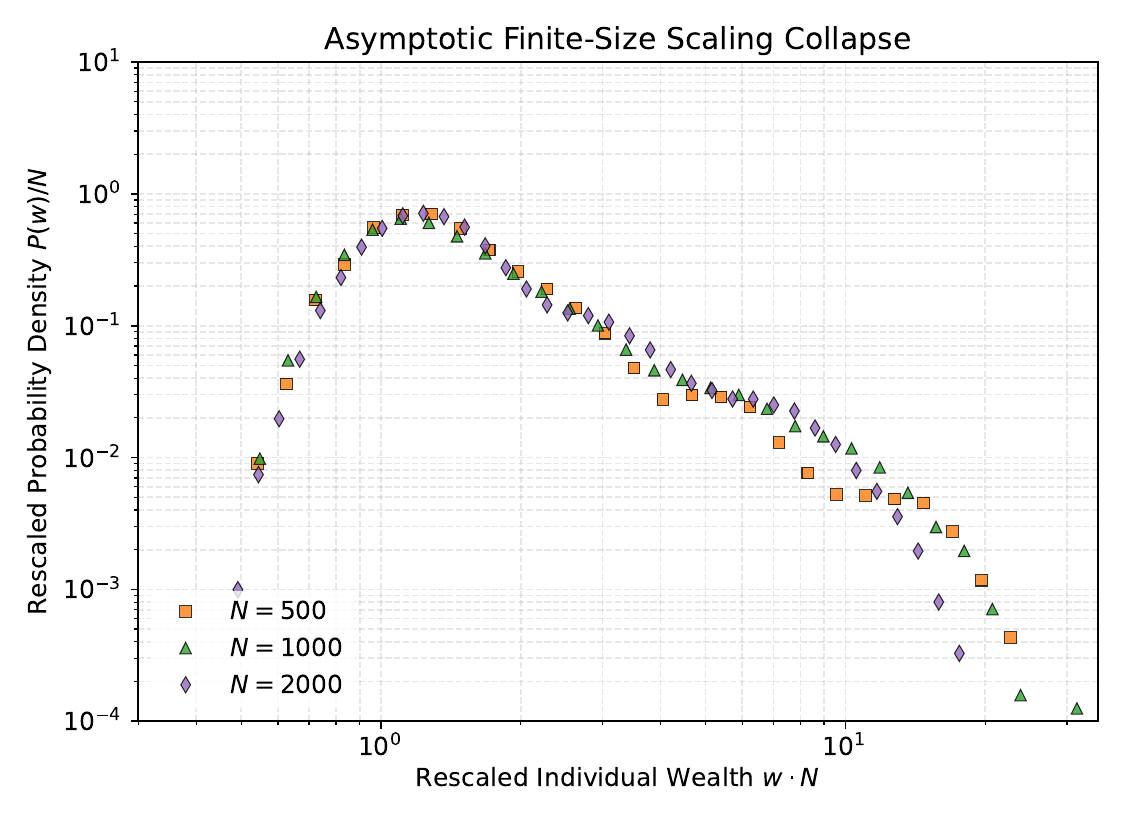}
\caption{Finite-size scaling data collapse for the stationary wealth distribution computed across macroscopic scales ($N = 500$, $1000$, and $2000$) under $\mu=0.55, \sigma=0.09$. The systematic superimposition of the curves into a unified log-log distribution profile establishes the scale-invariance of the underlying multi-commodity statistical attractor.}
\label{fig:sm_data_collapse}
\end{figure}

\begin{figure}[htbp]
\centering
\includegraphics[width=0.82\textwidth]{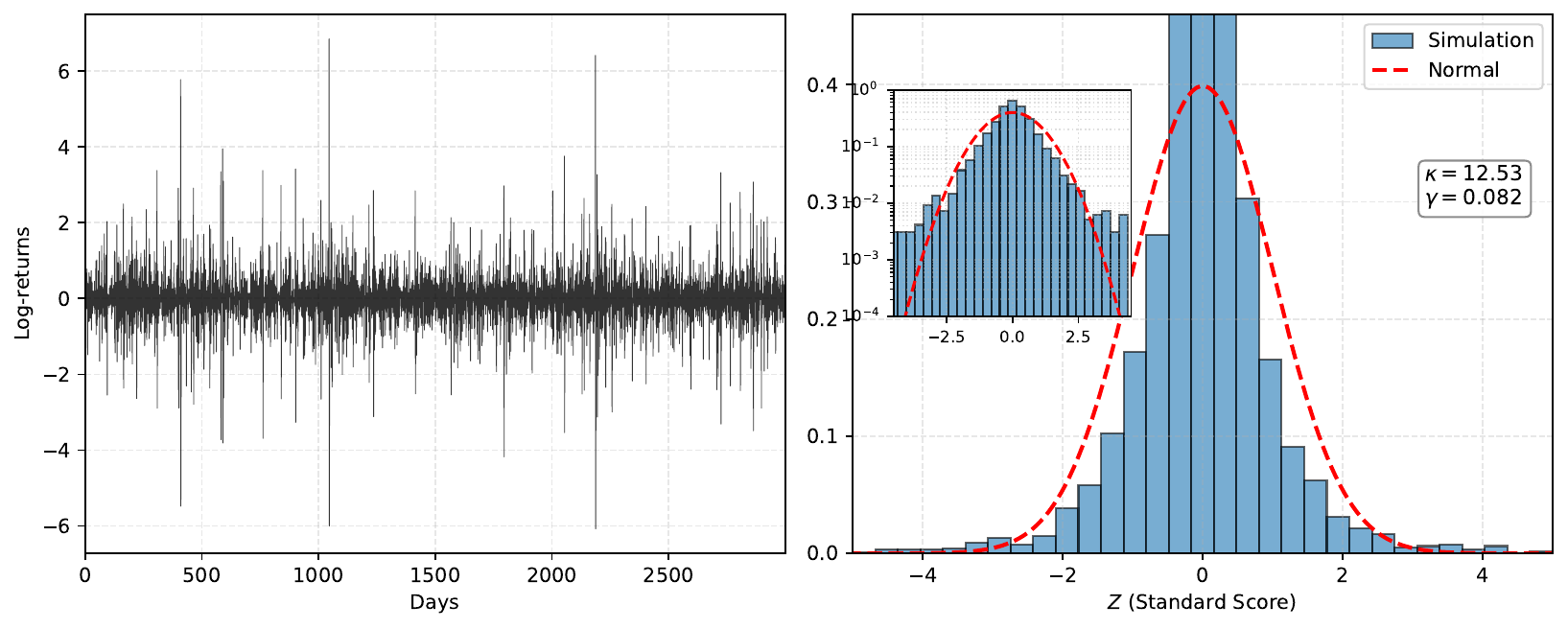}
\caption{System fluctuations for the largest simulated system size ($N=2000$) at $\mu=0.55$, $\sigma=0.09$. The continuous log-return trajectory and the standardized return distribution show persistence of intermittent, non-Gaussian fluctuations. The Pearson kurtosis is $\kappa=12.53$ and the skewness is $\gamma=0.082$.}
\label{fig:sm_finite_scaling}
\end{figure}

Furthermore, we evaluate the finite-size scaling properties of the stationary wealth distribution field. By invoking the standard scaling ansatz, we verify that the emergent probability density $P(w)$ satisfies data collapse under rescaled variables. As illustrated in Fig.~\ref{fig:sm_data_collapse}, when evaluating macroscopic system scales across $N \in \{500, 1000, 2000\}$, the rescaled probability density functions $P(w)/N$ plotted as a function of the scaled individual wealth $w \cdot N$ collapse systematically into a single, universal out-of-equilibrium master curve. This data collapse confirms the structural invariance of the distributed wealth phase and reinforces the asymptotic independence of the emergent statistical attractor.

\section{Short-Term Correlation and Volatility Memory}
\begin{figure}[htbp]
\centering
\includegraphics[width=0.72\textwidth]{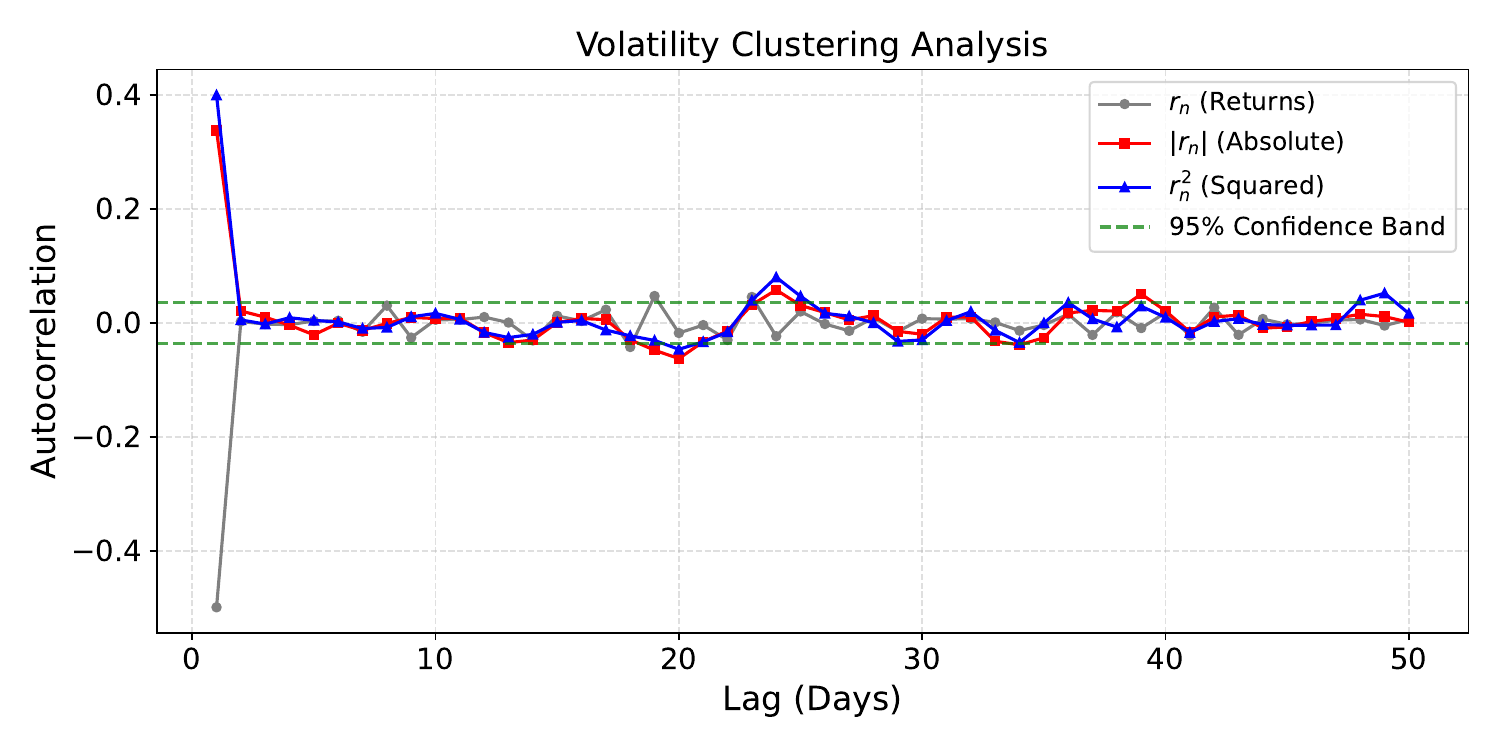}
\caption{Autocorrelation profiles up to 50 trading lags. The raw return series shows an isolated negative lag-one correlation, while the autocorrelations of $|r_n|$ and $r_n^2$ decay into the statistical 95\% confidence band over the tested lags.}
\label{fig:sm_acf}
\end{figure}

The autocorrelation functions of the return series are calculated for $r_n$, $|r_n|$, and $r_n^2$ under the representative parameter set. Figure~\ref{fig:sm_acf} shows the corresponding profiles.

These results indicate that the model generates short-lived correlations but does not produce long-lived volatility memory over the tested time window.

\end{document}